\documentclass[%
 reprint,
superscriptaddress,
 amsmath,amssymb,
 aps,pre,hyphens,floatfix
]{revtex4-2}
\usepackage{amsfonts}
\usepackage{amsmath}
\usepackage[]{amsmath}
\usepackage{amssymb}
\usepackage{multirow} 
\usepackage{enumerate}
\usepackage[usenames,dvipsnames,svgnames,table]{xcolor}
\usepackage{IEEEtrantools}
\usepackage{graphicx}
\usepackage[normalem]{ulem}  

\begin{document}

\preprint{APS/123-QED}

\title{Learning spatiotemporal features of absorbing-state phase transitions \\ with a CNN–Transformer network}
\author{Feng Gao}
\affiliation{Key Laboratory of Quark and Lepton Physics (MOE) and Institute of Particle Physics, Central China Normal University, Wuhan 430079, China}

\author{Jianmin Shen}
\affiliation{College of engineering and technology, Baoshan University, Baoshan 678000, China}
\affiliation{Key Laboratory of Quark and Lepton Physics (MOE) and Institute of Particle Physics, Central China Normal University, Wuhan 430079, China}

\author{Wei Li}
\email[]{liw@mail.ccnu.edu.cn}
\affiliation{Key Laboratory of Quark and Lepton Physics (MOE) and Institute of Particle Physics, Central China Normal University, Wuhan 430079, China}
\affiliation{SCIQ Lab, École Supérieure d'Informatique Électronique Automatique, Ivry-sur-Seine 94200, France}

\date{\today}

\begin{abstract}
Identifying critical points of nonequilibrium phase transitions from the spatiotemporal evolution of microscopic configurations is an important problem in statistical physics. In this work, we propose a hybrid neural network combining a one-dimensional convolutional neural network (CNN) with a Transformer to investigate absorbing-state phase transitions in the one-dimensional fixed-energy Manna model, the conserved threshold transfer process (CTTP), and the conserved lattice gas (CLG). The network takes sequences of raw configurations sampled at discrete time steps as input. A multiscale CNN extracts spatial features from individual configurations, while the Transformer captures temporal correlations among different stages of the dynamical evolution through a self-attention mechanism. By combining neural network predictions with finite-size scaling analysis, we obtain critical densities of $\zeta_c=0.949564$ and $\zeta_c=0.930219$ for the Manna and CTTP models, respectively. For the CLG model, the estimated pseudocritical densities remain close to the exact critical density of $\zeta_c=0.5$. Furthermore, an analysis of the attention weights for the Manna model reveals that the network assigns greater attention to later stages of the evolution in the subcritical and near-critical regimes than in the supercritical regime. These results demonstrate the potential of jointly learning spatial structures and temporal correlations for identifying critical points of absorbing-state phase transitions.
\end{abstract}

\maketitle

\section{Introduction}
\label{intro}

Phase transitions and critical phenomena are fundamental topics in statistical physics. Nonequilibrium systems exhibit a rich variety of collective behaviors arising from their underlying dynamical processes~\cite{odor2004universality}. Among them, absorbing-state phase transitions have attracted considerable attention because of their distinctive dynamical properties and universal critical behavior~\cite{hinrichsen2000non,lubeck2004universal}. Such transitions occur between an active phase, in which the system sustains dynamical activity in the thermodynamic limit, and an absorbing phase, in which the system eventually reaches a configuration from which it cannot escape. 

The presence of a conserved field coupled to the activity can substantially modify the critical behavior~\cite{rossi2000universality,le2015exact}, giving rise to absorbing-state phase transitions beyond the directed percolation universality class~\cite{janssen1981nonequilibrium,grassberger1981phase,janssen2005field}. Representative examples of particle-conserving systems include the fixed-energy Manna model~\cite{vespignani2000absorbing,dickman2001critical,lee2014universality}, the CTTP~\cite{lubeck2002scaling,basu2012fixed}, and the CLG~\cite{lubeck2001scaling,chatterjee2017multi}. In these systems, particles are redistributed according to local dynamical rules while the total particle number remains conserved. The particle density serves as the control parameter, and the density of active sites characterizes the dynamical state of the system~\cite{dickman1998self,rossi2000universality}. Although these models share the conservation of particle number, they differ in their local occupation constraints and particle transfer mechanisms.

Traditionally, the critical behavior of absorbing-state phase transitions is investigated through Monte Carlo simulations combined with finite-size scaling and dynamical scaling analyses~\cite{lubeck2003universal,dickman2001critical,lee2014critical}. In the subcritical regime, the activity density eventually vanishes as the system approaches an absorbing state, whereas in the supercritical regime, a finite activity density persists in the thermodynamic limit. At criticality, the ensemble-averaged activity density typically exhibits a power-law decay with time~\cite{hinrichsen2000non,lubeck2003universal,kwon2015critical}. However, critical slowing down and finite-size effects can complicate the accurate determination of critical points~\cite{fisher1972scaling,lubeck2003universal,dickman2001critical}. The distinct relaxation behaviors associated with different phases suggest that the temporal evolution of microscopic configurations contains valuable information for identifying nonequilibrium phase transitions.

In recent years, machine learning has been widely applied to statistical physics~\cite{carleo2019machine}, providing new approaches to phase classification~\cite{carrasquilla2017machine,beach2018machine}, critical point identification~\cite{van2017learning,liu2018discriminative}, critical exponent estimation~\cite{yoneda2023neural,shen2021supervised,chertenkov2023finite}, and physical feature extraction~\cite{wang2016discovering,hu2017discovering,ponte2017kernel}. Numerous studies have demonstrated that neural networks can directly extract features associated with phase transitions from microscopic configurations~\cite{carrasquilla2017machine,shen2021supervised}. Compared with equilibrium phase transitions, however, the application of machine learning to nonequilibrium phase transitions remains relatively limited. Existing studies have employed supervised learning~\cite{shen2021supervised,gao2026tricritical}, unsupervised learning~\cite{shen2021supervised,wang2025autoencoder}, and transfer learning~\cite{shen2022transfer} to investigate nonequilibrium critical phenomena. Gao used a multi-input branch autoencoder to learn multiscale and discrete temporal features in directed percolation~\cite{gao2025neural}. Van Nieuwenburg demonstrated that recurrent neural networks can identify phase transitions from dynamical observations~\cite{van2018learning}, highlighting the potential of temporal information for phase transition identification.

An important characteristic of nonequilibrium critical phenomena is that spatial and temporal correlations generally exhibit different scaling behavior. The spatial correlation length $\xi_{\perp}$ and the temporal correlation length $\xi_{\parallel}$ are related through the dynamic scaling relation $\xi_{\parallel}\propto\xi_{\perp}^{z}$, where $z$ is the dynamic critical exponent~\cite{hinrichsen2000non,lubeck2003universal}. Although individual configurations contain information about instantaneous spatial structures, they provide limited information about the evolution of these structures over time. Furthermore, directly processing complete spatiotemporal configurations does not necessarily account for the distinct physical roles of the spatial and temporal dimensions. CNN are well suited to extracting local spatial features~\cite{lecun2015deep,szegedy2015going}, while the self-attention mechanism of Transformers allows direct interactions between representations at different observation times~\cite{vaswani2017attention,dou2026transformer}. However, the joint application of multiscale spatial feature extraction and attention-based temporal modeling to particle-conserving absorbing-state phase transitions remains largely unexplored.

In this work, we propose a hybrid CNN--Transformer framework to investigate absorbing-state phase transitions in the one-dimensional fixed-energy Manna model, the CTTP, and the CLG. The proposed framework explicitly distinguishes between the spatial and temporal dimensions of the configuration sequences. A multiscale one-dimensional CNN with shared weights extracts spatial features from raw configurations sampled at discrete time steps. The resulting spatial representations are combined with logarithmic temporal encodings and subsequently processed by a Transformer encoder to capture temporal correlations across different time scales. We estimate the pseudocritical densities of the three models from the classification probabilities and investigate their finite-size dependence. Furthermore, we analyze the attention weights of the Transformer encoder to examine how the network integrates dynamical information from different stages of the evolution during phase classification.

\section{Models}

We study absorbing-state transitions in three one-dimensional lattice models with conserved particle number. In each model, local particle transfers redistribute \(N\) particles among \(L\) sites. If no further transfer is possible, the configuration remains frozen in an absorbing state. In the thermodynamic limit, increasing the particle density drives a transition from an absorbing phase to a phase with sustained activity.

\begin{figure}[htbp]
\centering
\includegraphics[width=.95\linewidth]{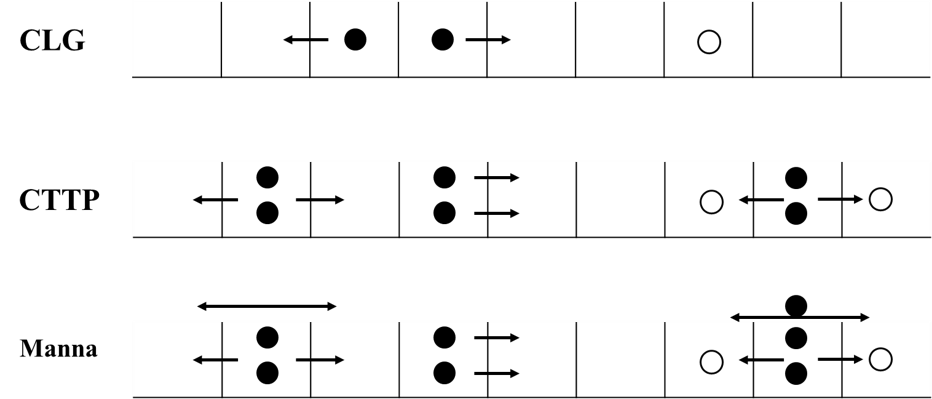}
\caption{Local update rules for the one-dimensional CLG, CTTP, and fixed-energy Manna model. Filled and open circles represent particles at active and inactive sites, respectively. Arrows indicate possible particle transfers. The two adjacent active particles in the CLG move in opposite directions if selected individually. In the CTTP and Manna model, both particles can move to the same neighbor or to different neighbors, subject to the occupancy constraint in the CTTP.}
\label{fig:rules}
\end{figure}

Let \(n_i(t)\) denote the number of particles at site \(i\) at time \(t\). The three models differ in the maximum site occupancy and the conditions under which particles can move (Fig.~\ref{fig:rules}).

In the conserved lattice gas, each site can accommodate at most one particle. A particle is active if one of its nearest neighbors is occupied and the other is vacant. Once selected, the active particle hops to the vacant neighboring site~\cite{chatterjee2017multi}. In the conserved threshold transfer process, each site can accommodate at most two particles, and only doubly occupied sites are active. When an active site is selected, both particles attempt to move to nearest-neighbor sites, subject to the occupancy constraint of the destination sites. Particles that fail to transfer remain at the original site~\cite{basu2012fixed}. In the fixed-energy Manna model~\cite{dickman2001critical,tapader2021density}, the site occupancy is unrestricted, and a site is active whenever $n_i(t)\geq 2$. Upon updating an active site, two particles are redistributed independently to the left or right nearest neighbor with equal probability, regardless of the occupancy of the destination sites.

The control parameter is the conserved particle density \(\zeta=N/L\). We characterize the instantaneous activity by the fraction of active sites,
\begin{equation}
  \rho_a(t)=\frac{N_a(t)}{L},
  \label{eq:activity}
\end{equation}
where \(N_a(t)\) is the number of active sites at time \(t\). The stationary value of this fraction serves as the order parameter~\cite{rossi2000universality,lubeck2002scaling}.

For each model, let \(\Delta=\zeta-\zeta_c\), where \(\zeta_c\) is the critical density. In the thermodynamic limit, the stationary activity vanishes on approaching the transition from the active phase~\cite{lubeck2003universal,lubeck2004universal} according to
\begin{equation}
  \rho_a^{\mathrm{st}}\propto\Delta^\beta
  \qquad (\Delta\to 0^+),
  \label{eq:stationary}
\end{equation}
where \(\beta\) is the order-parameter exponent. At \(\zeta_c\), for initial states with a finite density of active sites, the expected scaling form after the initial transient~\cite{lubeck2003universal,dickman2001critical} is
\begin{equation}
  \langle\rho_a(t)\rangle\propto t^{-\alpha},
  \label{eq:decay}
\end{equation}
where the brackets denote an average over independent realizations and \(\alpha\) is the critical decay exponent.

\begin{figure}[htbp]
\centering
\includegraphics[width=0.95\linewidth]{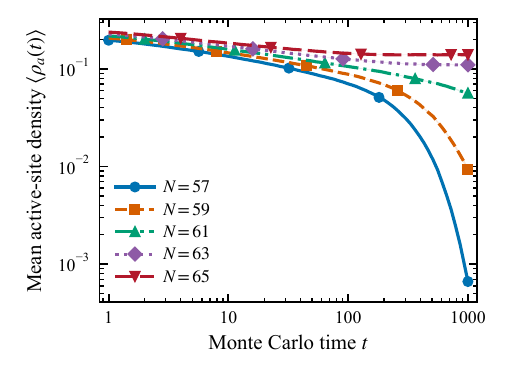}
\caption{Ensemble-averaged active-site density as a function of Monte Carlo time in the one-dimensional fixed-energy Manna model with \(L=64\). The five curves correspond to \(N=57,59,61,63,\) and \(65\) particles, in ascending order of activity. Both axes are logarithmic.}
\label{fig:activity}
\end{figure}

Figure~\ref{fig:activity} illustrates how the relaxation dynamics vary with particle number. For \(N=57\) and \(59\), the decay steepens at late times. For \(N=63\) and \(65\), the activity levels off within the observation window. At \(N=61\) (\(\zeta\simeq0.9531\)), the curve is approximately linear on logarithmic axes over an intermediate time interval. This behavior is consistent with near-critical relaxation.

The spatial correlation length \(\xi_\perp\) and the correlation time \(\xi_\parallel\) characterize the distance and time over which activity fluctuations remain correlated. Near the transition, they scale as~\cite{hinrichsen2000non,lubeck2004universal}
\begin{equation}
  \xi_\perp\propto|\Delta|^{-\nu_\perp},
  \qquad
  \xi_\parallel\propto|\Delta|^{-\nu_\parallel}.
  \label{eq:correlations}
\end{equation}
Eliminating \(|\Delta|\) gives \(\xi_\parallel\propto\xi_\perp^z\), where \(z=\nu_\parallel/\nu_\perp\) is the dynamic exponent. At criticality, the finite system size limits the spatial correlation length to order \(L\), yielding a characteristic time \(t_L\propto L^z\)~\cite{lubeck2003universal}.

Two configurations with the same active-site density can occur along trajectories in which activity grows, decays slowly, or rapidly approaches zero. To distinguish these trajectories, we apply a shared convolutional neural network to each snapshot of the site occupation numbers. The resulting feature vectors describe spatial patterns at successive times. We combine each vector with an encoding of its sampling time and pass the sequence to a Transformer in chronological order. This allows the model to use both the spatial distribution of particles and its temporal evolution to estimate the critical density.

\section{Neural network architecture}

\begin{figure*}[htbp]
    \centering
    \includegraphics[width=1\textwidth,trim=10bp 415bp 450bp 8bp,clip]{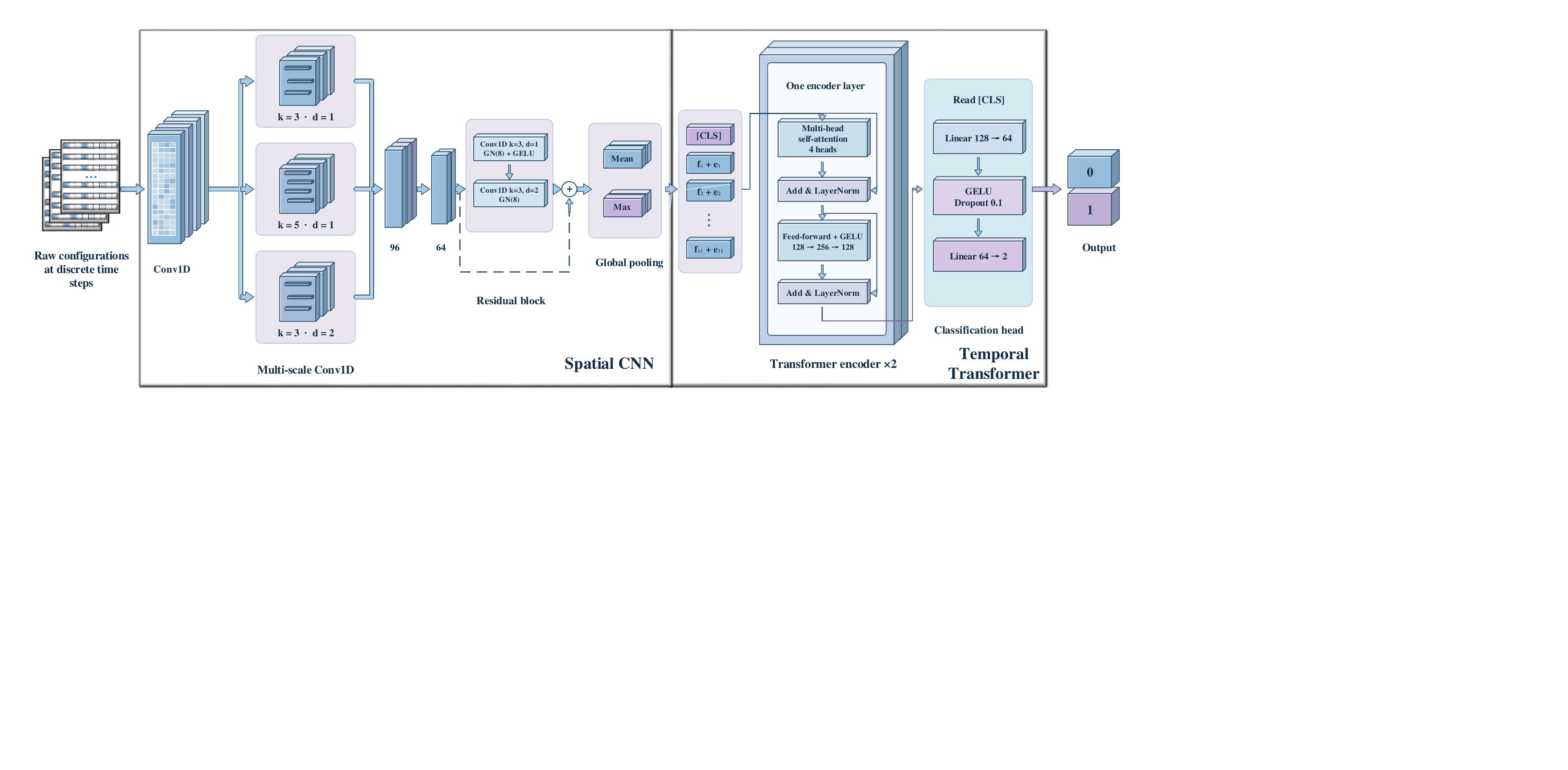}
    \caption{
    Architecture of the CNN--Transformer network for identifying absorbing-state phase transitions. The spatial CNN extracts multiscale spatial features from raw configurations sampled at discrete time steps using parallel convolutions, a residual block, and global pooling. The extracted spatial features are combined with logarithmic temporal encodings and subsequently processed by a Transformer encoder to capture temporal correlations. The final representation of the classification token $[\mathrm{CLS}]$ is used to determine the classification probabilities of the absorbing and active phases. Here, $k$ and $d$ denote the convolutional kernel size and dilation rate, respectively.
    }
    \label{fig:architecture}
\end{figure*}

To extract both spatial and temporal features of nonequilibrium phase transitions, we construct a hybrid neural network combining a one-dimensional CNN with a Transformer, as illustrated in Fig.~\ref{fig:architecture}. The network consists of three main components: a spatial feature extraction module, a temporal feature extraction module, and a classification module. The input comprises a sequence of raw configurations sampled at discrete time steps from Monte Carlo simulations. A one-dimensional CNN with shared weights first extracts spatial features from individual configurations. The Transformer subsequently captures temporal correlations among these spatial representations, and the resulting spatiotemporal features are used for phase classification.

For a one-dimensional lattice system of size $L$, each input sample consists of raw occupation-number configurations at 11 different observation times and is represented by a matrix $\mathbf{X}\in\mathbb{R}^{11\times L}$. The spatial feature extraction module first maps the original site occupation numbers into multichannel feature representations through a one-dimensional convolutional layer. Motivated by the multiscale nature of spatial correlations near criticality, we introduce a multiscale convolutional module consisting of three parallel convolutional branches~\cite{szegedy2015going} with different kernel sizes and dilation rates~\cite{yu2015multi}. These branches extract complementary features of local particle arrangements over different spatial ranges and sampling intervals. The resulting feature maps are concatenated along the channel dimension and integrated through a $1\times1$ convolution~\cite{lin2013network}. Circular padding is employed throughout the spatial convolutional layers to preserve the periodic boundary conditions of the lattice systems.

Following multiscale feature fusion, a residual block is introduced to further refine the spatial representations. The combination of standard and dilated convolutions expands the receptive field, while the residual connection preserves the previously extracted multiscale features and facilitates gradient propagation during training~\cite{he2016deep}. Global average pooling and global max pooling are subsequently applied along the spatial dimension to characterize the mean and maximum responses of each feature channel, respectively. The two pooling outputs are concatenated to obtain a 128-dimensional feature vector for each configuration. Sharing the CNN weights across all observation times ensures a consistent spatial representation throughout the evolution process. 

Specifically, the logarithmically transformed observation times are normalized to the interval $[0,10]$ according to
\begin{equation}
\tau_j =
10\frac{\ln t_j-\ln t_{\min}}
{\ln t_{\max}-\ln t_{\min}},
\end{equation}
where $t_{\min}$ and $t_{\max}$ denote the minimum and maximum observation times, respectively. The temporal encoding is then generated using sinusoidal functions~\cite{vaswani2017attention} and added to the corresponding spatial feature vector as
\begin{equation}
\mathbf{z}_j=\mathbf{f}_j+\mathrm{PE}(\tau_j),
\end{equation}
where $\mathbf{f}_j$ denotes the spatial feature vector at time $t_j$ and $\mathrm{PE}(\tau_j)$ represents the corresponding temporal encoding.

To capture the dynamical evolution of the system, the extracted spatial feature vectors are arranged in chronological order and supplemented with temporal encodings. Motivated by the power-law decay of the activity density at criticality, we apply a logarithmic transformation to the observation times, followed by normalization and sinusoidal temporal encoding. The resulting temporal encodings are added to the corresponding spatial feature vectors. This procedure incorporates information about the observation times and their relative temporal scales into the feature representations, facilitating the characterization of dynamical behavior across different stages of the evolution.

The temporal correlations are modeled through the scaled dot-product attention mechanism~\cite{vaswani2017attention},
\begin{equation}
\operatorname{Attention}(Q,K,V)
=
\operatorname{softmax}
\left(
\frac{QK^{T}}{\sqrt{d_k}}
\right)V,
\end{equation}
where $Q$, $K$, and $V$ denote the query, key, and value matrices, respectively, and $d_k$ is the dimension of the key vectors. This mechanism allows each temporal representation to incorporate information from all sampled observation times.

A learnable classification token, denoted by $\mathrm{CLS}$, is prepended to the feature sequence~\cite{devlin2019bert}, which is subsequently fed into a Transformer comprising two stacked encoder layers. Each encoder layer primarily consists of a multi-head self-attention mechanism and a feed-forward neural network. By evaluating the relationships between feature representations at different observation times, the multi-head self-attention mechanism adaptively integrates spatial information across multiple temporal scales. The feed-forward neural network further performs nonlinear transformations on the integrated features. This architecture enables the network to exploit the temporal evolution of spatial structures to distinguish the decay of activity in the absorbing phase from sustained activity in the active phase.

Finally, the output representation of the $\mathrm{CLS}$ token from the last Transformer encoder layer is extracted as a global spatiotemporal representation of the evolution process and passed to a fully connected classification module. The softmax function converts the resulting logits into classification probabilities for the absorbing and active phases, which are subsequently used to estimate the critical point.

\section{Results}

To investigate the ability of the proposed CNN--Transformer network to identify absorbing-state phase transitions, we perform numerical simulations for the one-dimensional Manna, CTTP, and CLG models with system sizes of $L=64$, $128$, $256$, $512$, and $1024$. For each model and system size, datasets are generated independently, and a separate neural network is trained. Each sample consists of 11 raw configurations extracted from a single Monte Carlo trajectory and arranged in chronological order.

\begin{figure*}[htbp]
\centering
\setlength{\tabcolsep}{1pt}\begin{tabular}{ccc}   
    \includegraphics[width=0.32\textwidth]{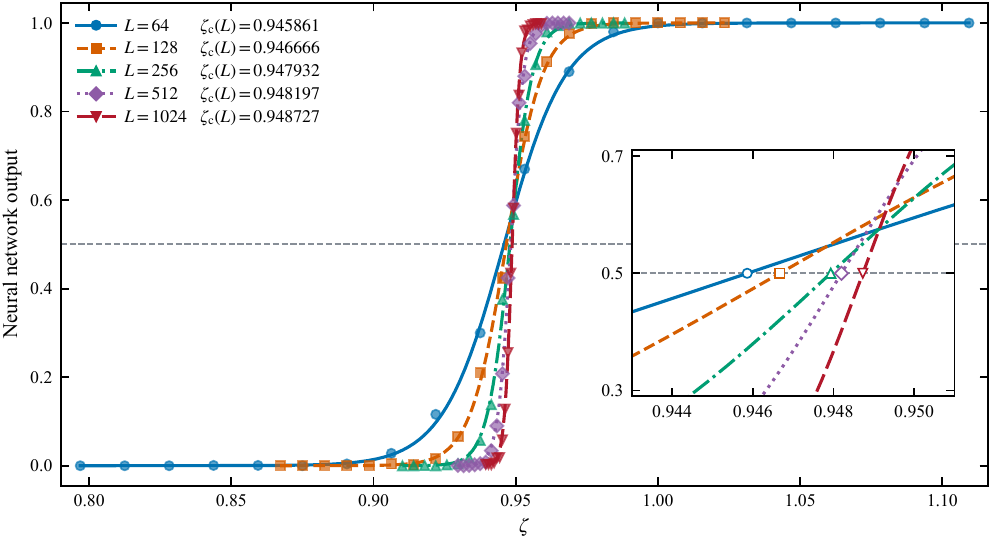} &
    \includegraphics[width=0.32\textwidth]{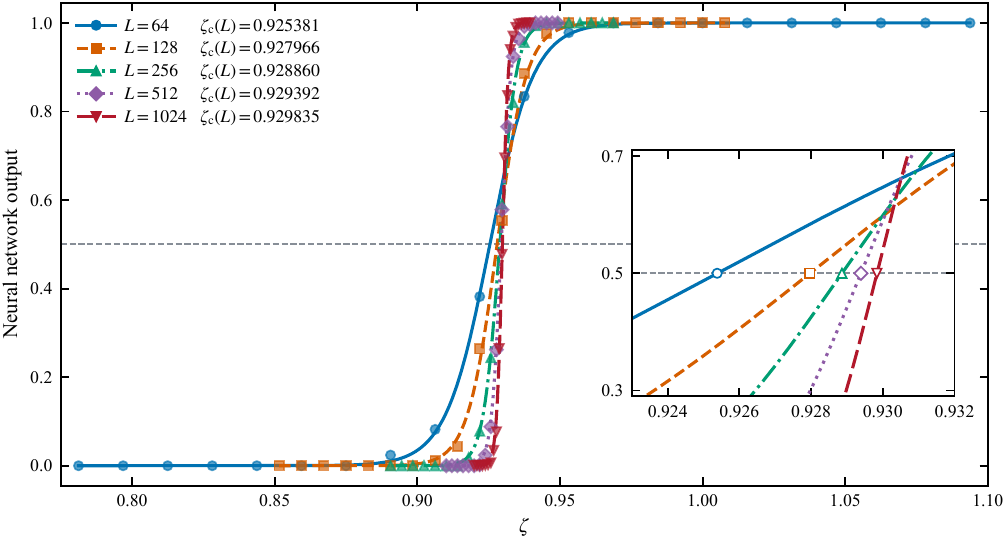} &
    \includegraphics[width=0.32\textwidth]{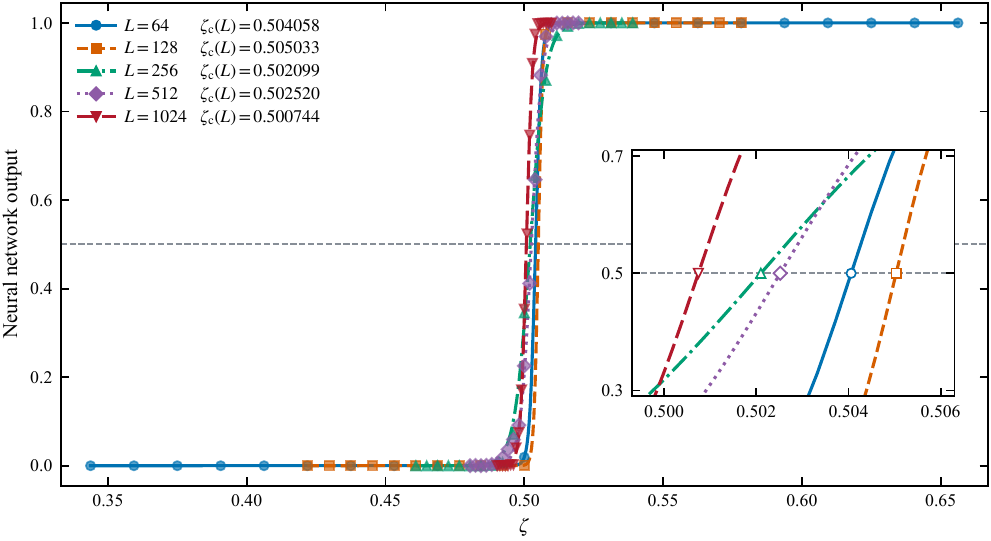}\\
    (a) &  (b)&  (c)
\end{tabular}
\caption{Average neural network output probability of the active phase as a function of particle density $\zeta$ for the one-dimensional (a) Manna, (b) CTTP, and (c) CLG models at different system sizes. The horizontal dashed lines indicate a classification probability of 0.5. The insets show enlarged views of the transition regions.}
\label{fig:prediction}
\end{figure*}

For each system size, we define $N_0=\mathrm{round}(L\zeta_{\mathrm{ref}})$, where $\zeta_{\mathrm{ref}}$ denotes the reference critical density of the corresponding model~\cite{dickman2001critical,basu2012fixed,chatterjee2017multi}. The particle number $N$ ranges from $N_0-10$ to $N_0+10$ in increments of one particle, yielding 21 different particle densities with $\zeta=N/L$. The five lowest and five highest densities are selected as the training regions and assigned labels 0 and 1, corresponding to the absorbing and active phases, respectively. At each of these densities, 1000 independent samples are generated and randomly divided into training and validation sets in a ratio of 9:1. An additional 500 independent samples are generated at each density for testing. Consequently, the training, validation, and test sets contain 9000, 1000, and 5000 samples, respectively, for each model and system size. For the remaining 11 densities near the critical point, 500 independent samples are generated at each density to investigate the variation of the network output across the transition region.

\begin{figure*}[htbp]
\centering
\setlength{\tabcolsep}{1pt}\begin{tabular}{cc}   
    \includegraphics[width=0.48\textwidth]{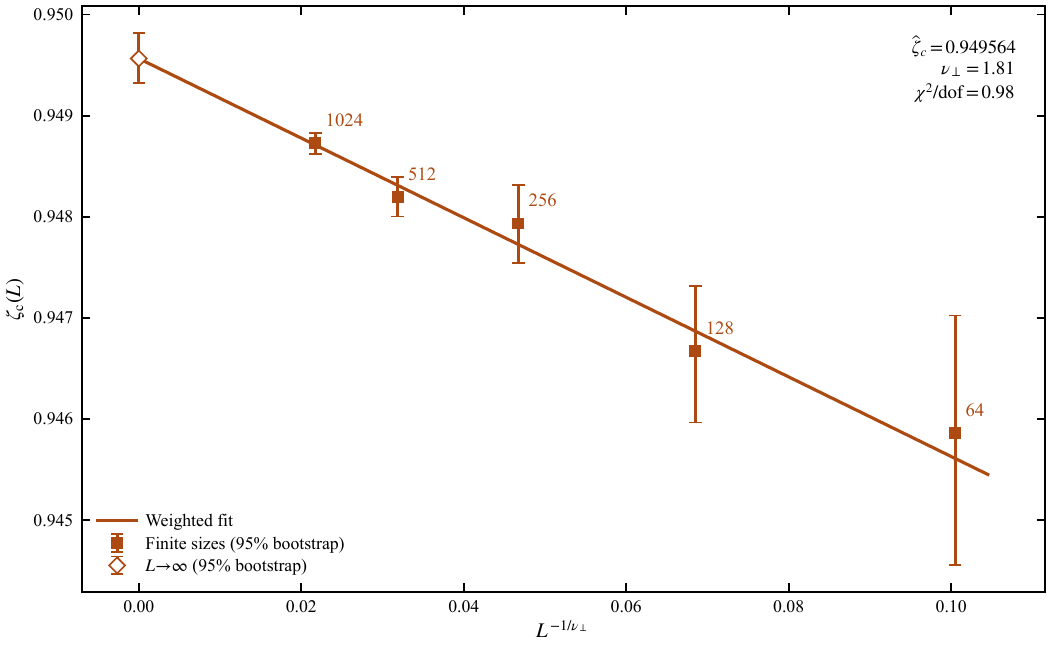} & 
    \includegraphics[width=0.48\textwidth]{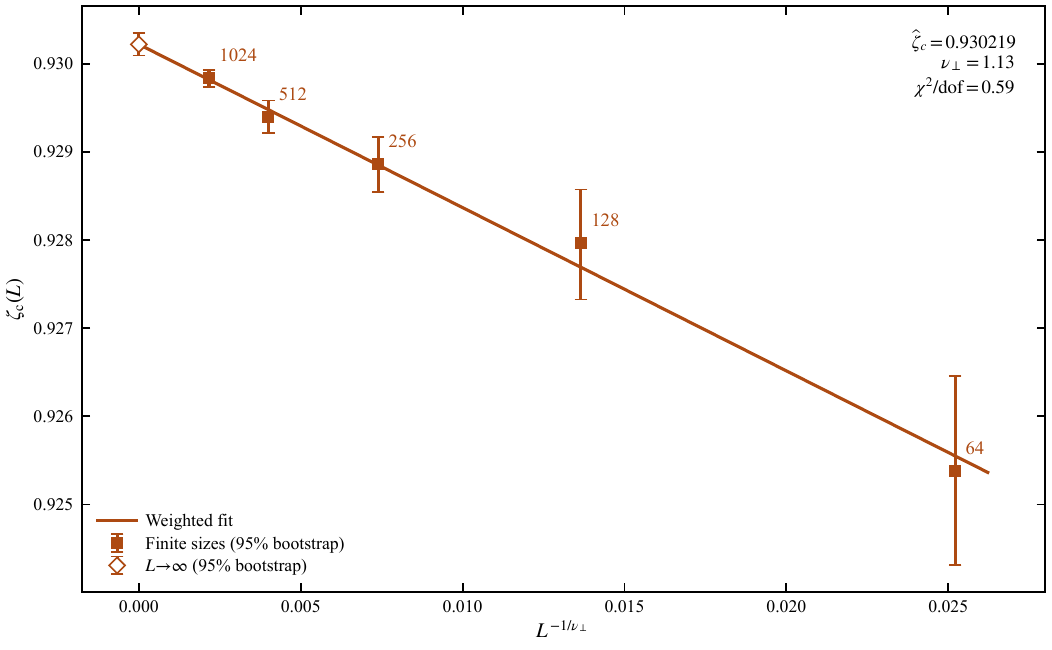}\\
    (a) &  (b)
\end{tabular}
\caption{Finite-size scaling of the pseudocritical densities
    obtained by the CNN--Transformer network for
    (a) the Manna model and (b) the CTTP model.
    The solid lines represent weighted linear fits
    according to Eq.~\eqref{eq:finite_size_scaling}.
    The open diamonds indicate the extrapolated
    critical densities in the thermodynamic limit.
    Error bars represent 95\% bootstrap confidence
    intervals~\cite{efron1992bootstrap}.}
\label{fig:finite_size}
\end{figure*}

After training, the network is applied to configurations at different particle densities. The classification probabilities are averaged over the corresponding Monte Carlo samples. Figure~\ref{fig:prediction} shows the average output probability of the active phase as a function of the particle density $\zeta$ for the three models at different system sizes. As the particle density increases, the output probability gradually increases from approximately zero to unity, indicating a transition from the absorbing phase to the active phase. Following probability-based approaches to finite-size phase classification~\cite{carrasquilla2017machine,chertenkov2023finite}, we define the pseudocritical density $\zeta_c(L)$ by the equal-probability condition
\begin{equation}
\overline{P}_{\mathrm{act}}(\zeta_c(L),L)
=0.5.
\label{eq:critical_probability}
\end{equation}

For the Manna and CTTP models, the transition curves become increasingly steep with increasing system size, and the corresponding pseudocritical densities gradually shift toward higher particle densities. Specifically, as the system size increases from $L=64$ to $L=1024$, the estimated pseudocritical density increases from 0.945861 to 0.948727 for the Manna model and from 0.925381 to 0.929835 for the CTTP model. These results exhibit a systematic dependence on the system size, allowing the critical densities in the thermodynamic limit to be estimated through finite-size scaling.

According to finite-size scaling theory~\cite{fisher1972scaling,lubeck2003universal}, the pseudocritical density of a finite system approaches the critical density in the thermodynamic limit as
\begin{equation}
\zeta_c(L)=\zeta_c+AL^{-1/\nu_{\perp}},
\label{eq:finite_size_scaling}
\end{equation}
where $\zeta_c$ denotes the critical density in the thermodynamic limit, $A$ is a nonuniversal constant, and $\nu_{\perp}$ is the spatial correlation length exponent. Therefore, the critical density can be estimated by extrapolating $\zeta_c(L)$ to $L^{-1/\nu_{\perp}}=0$.

As shown in Fig.~\ref{fig:finite_size}, the pseudocritical densities obtained by the neural network exhibit an approximately linear dependence on $L^{-1/\nu_{\perp}}$ for both the Manna and CTTP models. We fix $\nu_{\perp}=1.81$ for the Manna model~\cite{dickman2001critical,tapader2021density} and $\nu_{\perp}=1.13$ for the CTTP~\cite{basu2012fixed}. The weighted linear fits yield critical densities of $\zeta_c=0.949564$ for the Manna model and $\zeta_c=0.930219$ for the CTTP model.The corresponding reduced chi-squared values are 0.98 and 0.59, respectively, indicating that the finite-size scaling relation provides a satisfactory description of the numerical results for both models. 


\begin{figure*}[htbp]
\centering
\setlength{\tabcolsep}{1pt}\begin{tabular}{cc}   
    \includegraphics[width=0.48\textwidth]{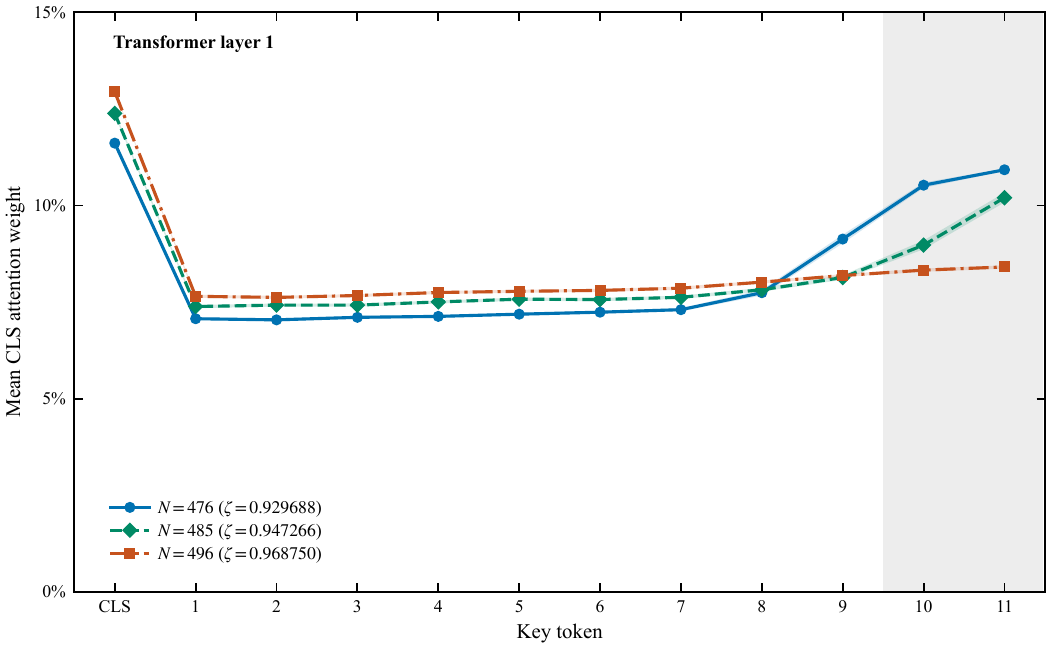} & 
    \includegraphics[width=0.48\textwidth]{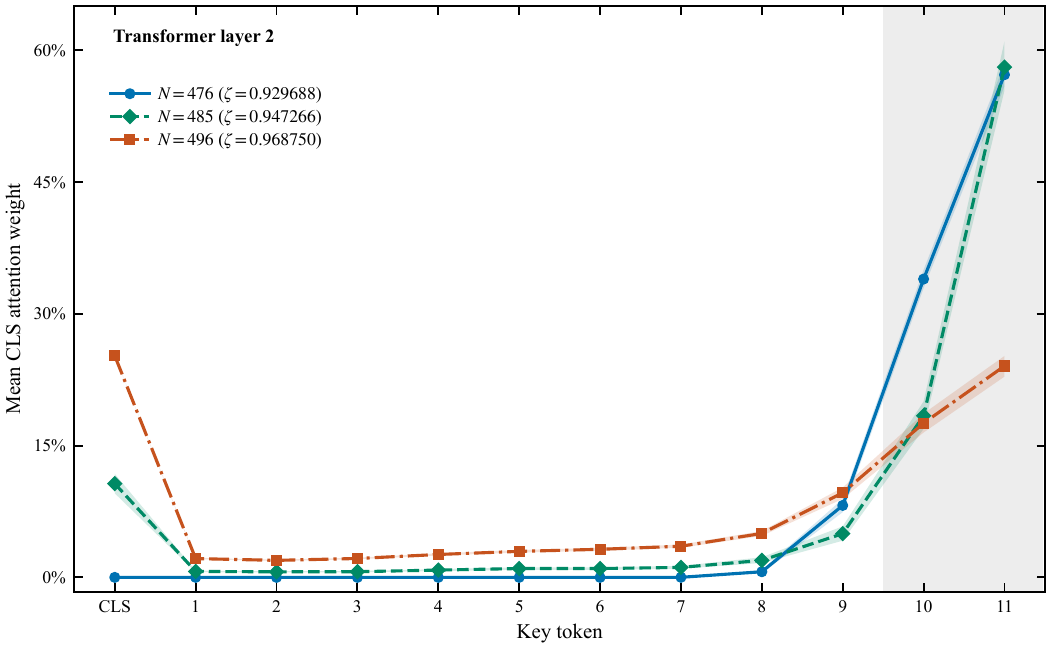}\\
    (a) &  (b)
\end{tabular}
\caption{Mean attention weights of the classification token $[\mathrm{CLS}]$ in (a) the first and (b) the second Transformer encoder layers for the Manna model with $L=512$. The three curves correspond to particle numbers $N=476$, $485$, and $496$, respectively. The shaded regions highlight the final two observation times.}
\label{fig:attention}
\end{figure*}

For the CLG model, the pseudocritical densities obtained for different system sizes remain close to $\zeta=0.5$ and exhibit small nonmonotonic fluctuations with increasing system size. In particular, the estimated pseudocritical density reaches 0.500744 for $L=1024$. The absence of a clear monotonic finite-size shift makes the extrapolation based on Eq.~\eqref{eq:finite_size_scaling} unreliable. Considering the concentration of the estimated pseudocritical densities near 0.5~\cite{chatterjee2017multi}, we adopt $\zeta_c=0.5$ in the thermodynamic limit.


To further investigate how the Transformer captures the temporal evolution of the system, we examine the attention weights of the classification token $[\mathrm{CLS}]$ in the two Transformer encoder layers. Taking the Manna model with $L=512$ as an example, we select three particle numbers, $N=476$, $485$, and $496$, corresponding to particle densities of $\zeta=0.929688$, $0.947266$, and $0.968750$, respectively. These densities represent the subcritical, near-critical, and supercritical regimes.

As shown in Fig.~\ref{fig:attention}(a), the attention weights in the first Transformer layer are relatively uniform across the early and intermediate observation times for all three particle densities, with values ranging approximately from 7\% to 8\%. Differences between the attention distributions become more pronounced at later observation times, particularly in the subcritical regime.

In the second Transformer layer, the attention distribution exhibits a more pronounced dependence on the observation time, as shown in Fig.~\ref{fig:attention}(b). For $N=476$ and $485$, the attention weights assigned to the final observation time reach approximately 58\%, whereas the corresponding weight for $N=496$ is approximately 24\%. Furthermore, the attention weights assigned to the penultimate observation time are approximately 34\% and 19\% for $N=476$ and $485$, respectively. Compared with the subcritical and near-critical regimes, the attention weights in the supercritical regime are distributed more broadly across the observation times.

These results indicate that the Transformer adaptively assigns different attention weights to temporal representations depending on the particle density. The increased attention to later observation times in the subcritical and near-critical regimes is consistent with the importance of late-time relaxation dynamics in distinguishing absorbing-state phase transitions. The attention distributions provide insight into how temporal information is integrated during phase classification.

\section{Conclusion}

In this work, we proposed a hybrid neural network combining a one-dimensional CNN with a Transformer to identify critical points of nonequilibrium absorbing-state phase transitions. Taking the one-dimensional fixed-energy Manna model, the CTTP, and the CLG as representative examples, we investigated the effectiveness of the proposed framework in identifying phase transitions from raw configurations sampled at discrete time steps. The spatial CNN extracts multiscale features of particle configurations, while the temporal Transformer captures the correlations between spatial representations at different stages of the dynamical evolution. By integrating spatial and temporal information, the network distinguishes between the absorbing and active phases.

The numerical results show that the proposed network can identify the transition regions of all three models across different system sizes. By combining neural network predictions with finite-size scaling analysis, we obtained critical densities of $\zeta_c=0.949564$ and $\zeta_c=0.930219$ for the Manna and CTTP models, respectively. For the CLG model, the estimated pseudocritical densities exhibit small nonmonotonic fluctuations near $\zeta_c=0.5$, consistent with the known critical density of the one-dimensional CLG model.

Furthermore, an analysis of the attention weights in the Transformer encoder reveals that the network assigns different weights to configurations at different stages of the evolution. For the Manna model, the attention weights become increasingly concentrated on later observation times in the subcritical and near-critical regimes, whereas they are distributed more broadly across observation times in the supercritical regime. These observations suggest that the Transformer adaptively integrates temporal information associated with different dynamical regimes and highlight the potential importance of late-time relaxation dynamics in identifying absorbing-state phase transitions.

Overall, the proposed CNN--Transformer framework provides an approach to investigating nonequilibrium phase transitions by jointly exploiting spatial structures and their temporal evolution. Future work will focus on disentangling the contributions of spatial and temporal features to phase identification, exploring the generalization capability of the network across different system sizes, and extending this framework to other nonequilibrium systems with more complex dynamical behavior.

\section{Acknowledgements}
This work was supported in part by the National Key Research and Development Program of China under Grant No. 2024YFA1611003, Yunnan Fundamental Research Projects (Grant NO. 202401AU070035), the Special Basic Cooperative Research Programs of Yunnan Provincial Undergraduate Universities’ Association (grant NO. 202501BA070001-113), and the 111 Project 2.0, with Grant No. BP0820038.

\section{Data sets}
The detailed algorithms of how to generate raw data and implement machine learning are shown in the GitHub link {https://github.com/Gao-DaFeng/Directed-Percolation-ML}.

\bibliographystyle{apsrev4-2}
\bibliography{ref}

@article{carrasquilla2017machine,
  title={Machine learning phases of matter},
  author={Carrasquilla, Juan and Melko, Roger G},
  journal={Nature physics},
  volume={13},
  number={5},
  pages={431--434},
  year={2017},
  publisher={Nature Publishing Group UK, London}
}

@article{hinrichsen2000non,
  title={Non-equilibrium critical phenomena and phase transitions into absorbing states},
  author={Hinrichsen, Haye},
  journal={Advances in physics},
  volume={49},
  number={7},
  pages={815--958},
  year={2000},
  publisher={Taylor \& Francis}
}

@article{lubeck2004universal,
  title={Universal scaling behavior of non-equilibrium phase transitions},
  author={L{\"u}beck, Sven},
  journal={International Journal of Modern Physics B},
  volume={18},
  number={31n32},
  pages={3977--4118},
  year={2004},
  publisher={World Scientific}
}

@article{hu2017discovering,
  title={Discovering phases, phase transitions, and crossovers through unsupervised machine learning: A critical examination},
  author={Hu, Wenjian and Singh, Rajiv RP and Scalettar, Richard T},
  journal={Physical Review E},
  volume={95},
  number={6},
  pages={062122},
  year={2017},
  publisher={APS}
}

@article{shen2022transfer,
  title={Transfer learning of phase transitions in percolation and directed percolation},
  author={Shen, Jianmin and Liu, Feiyi and Chen, Shiyang and Xu, Dian and Chen, Xiangna and Deng, Shengfeng and Li, Wei and Papp, G{\'a}bor and Yang, Chunbin},
  journal={Physical Review E},
  volume={105},
  number={6},
  pages={064139},
  year={2022},
  publisher={APS}
}

@article{shen2021supervised,
  title={Supervised and unsupervised learning of directed percolation},
  author={Shen, Jianmin and Li, Wei and Deng, Shengfeng and Zhang, Tao},
  journal={Physical Review E},
  volume={103},
  number={5},
  pages={052140},
  year={2021},
  publisher={APS}
}

@article{van2017learning,
  title={Learning phase transitions by confusion},
  author={Van Nieuwenburg, Evert PL and Liu, Ye-Hua and Huber, Sebastian D},
  journal={Nature Physics},
  volume={13},
  number={5},
  pages={435--439},
  year={2017},
  publisher={Nature Publishing Group UK, London}
}

@article{wang2016discovering,
  title={Discovering phase transitions with unsupervised learning},
  author={Wang, Lei},
  journal={Physical Review B},
  volume={94},
  number={19},
  pages={195105},
  year={2016},
  publisher={American Physical Society}
}

@article{van2018learning,
  title={Learning phase transitions from dynamics},
  author={van Nieuwenburg, Evert and Bairey, Eyal and Refael, Gil},
  journal={Physical Review B},
  volume={98},
  number={6},
  pages={060301},
  year={2018},
  publisher={APS}
}

@article{gao2026tricritical,
  title={The tricritical point of tricritical directed percolation based on neural network},
  author={Gao, Feng and Shen, Jianmin and Wang, Shanshan and Li, Wei and Xu, Dian},
  journal={Physica A: Statistical Mechanics and its Applications},
  pages={131634},
  year={2026},
  publisher={Elsevier}
}

@article{gao2025neural,
  title={Neural network learning of multi-scale and discrete temporal features in directed percolation},
  author={Gao, Feng and Shen, Jianmin and Wang, Shanshan and Li, Wei and Xu, Dian},
  journal={Physics Letters A},
  pages={131071},
  year={2025},
  publisher={Elsevier}
}

@article{dickman1998self,
  title={Self-organized criticality as an absorbing-state phase transition},
  author={Dickman, Ronald and Vespignani, Alessandro and Zapperi, Stefano},
  journal={Physical Review E},
  volume={57},
  number={5},
  pages={5095},
  year={1998},
  publisher={APS}
}

@article{vespignani2000absorbing,
  title={Absorbing-state phase transitions in fixed-energy sandpiles},
  author={Vespignani, Alessandro and Dickman, Ronald and Munoz, Miguel A and Zapperi, Stefano},
  journal={Physical Review E},
  volume={62},
  number={4},
  pages={4564},
  year={2000},
  publisher={APS}
}

@article{rossi2000universality,
  title={Universality class of absorbing phase transitions with a conserved field},
  author={Rossi, Michela and Pastor-Satorras, Romualdo and Vespignani, Alessandro},
  journal={Physical review letters},
  volume={85},
  number={9},
  pages={1803},
  year={2000},
  publisher={APS}
}

@article{lubeck2003universal,
  title={Universal finite-size scaling behavior and universal dynamical scaling behavior of absorbing phase transitions with a conserved field},
  author={L{\"u}beck, S and Heger, PC},
  journal={Physical Review E},
  volume={68},
  number={5},
  pages={056102},
  year={2003},
  publisher={APS}
}

@article{dickman2001critical,
  title={Critical behavior of a one-dimensional fixed-energy stochastic sandpile},
  author={Dickman, Ronald and Alava, Mikko and Munoz, Miguel A and Peltola, Jarkko and Vespignani, Alessandro and Zapperi, Stefano},
  journal={Physical Review E},
  volume={64},
  number={5},
  pages={056104},
  year={2001},
  publisher={APS}
}

@article{lee2014universality,
  title={Universality class of the conserved Manna model in one dimension},
  author={Lee, Sang Bub},
  journal={Physical Review E},
  volume={89},
  number={6},
  pages={060101},
  year={2014},
  publisher={APS}
}

@article{tapader2021density,
  title={Density relaxation in conserved Manna sandpiles},
  author={Tapader, Dhiraj and Pradhan, Punyabrata and Dhar, Deepak},
  journal={Physical Review E},
  volume={103},
  number={3},
  pages={032122},
  year={2021},
  publisher={APS}
}

@article{lubeck2002scaling,
  title={Scaling behavior of the conserved transfer threshold process},
  author={L{\"u}beck, S},
  journal={Physical Review E},
  volume={66},
  number={4},
  pages={046114},
  year={2002},
  publisher={APS}
}

@article{lubeck2001scaling,
  title={Scaling behavior of the absorbing phase transition in a conserved lattice gas around the upper critical dimension},
  author={L{\"u}beck, S},
  journal={Physical Review E},
  volume={64},
  number={1},
  pages={016123},
  year={2001},
  publisher={APS}
}

@article{carleo2019machine,
  title={Machine learning and the physical sciences},
  author={Carleo, Giuseppe and Cirac, Ignacio and Cranmer, Kyle and Daudet, Laurent and Schuld, Maria and Tishby, Naftali and Vogt-Maranto, Leslie and Zdeborov{\'a}, Lenka},
  journal={Reviews of Modern Physics},
  volume={91},
  number={4},
  pages={045002},
  year={2019},
  publisher={APS}
}

@article{wang2025autoencoder,
  title={Autoencoder-assisted study of directed percolation with spatial long-range interactions},
  author={Wang, Yanyang and Yang, Yuxiang and Li, Wei},
  journal={Machine Learning: Science and Technology},
  volume={6},
  number={1},
  pages={015051},
  year={2025},
  publisher={IOP Publishing}
}

@article{lecun2015deep,
  title={Deep learning},
  author={LeCun, Yann and Bengio, Yoshua and Hinton, Geoffrey},
  journal={nature},
  volume={521},
  number={7553},
  pages={436--444},
  year={2015},
  publisher={Nature Publishing Group UK, London}
}

@inproceedings{szegedy2015going,
  title={Going deeper with convolutions},
  author={Szegedy, Christian and Liu, Wei and Jia, Yangqing and Sermanet, Pierre and Reed, Scott and Anguelov, Dragomir and Erhan, Dumitru and Vanhoucke, Vincent and Rabinovich, Andrew},
  booktitle={Proceedings of the IEEE conference on computer vision and pattern recognition},
  pages={1--9},
  year={2015}
}

@inproceedings{he2016deep,
  title={Deep residual learning for image recognition},
  author={He, Kaiming and Zhang, Xiangyu and Ren, Shaoqing and Sun, Jian},
  booktitle={Proceedings of the IEEE conference on computer vision and pattern recognition},
  pages={770--778},
  year={2016}
}

@article{yu2015multi,
  title={Multi-scale context aggregation by dilated convolutions},
  author={Yu, Fisher and Koltun, Vladlen},
  journal={arXiv preprint arXiv:1511.07122},
  year={2015}
}

@article{vaswani2017attention,
  title={Attention is all you need},
  author={Vaswani, Ashish},
  journal={arXiv preprint arXiv:1706.03762},
  year={2017}
}

@article{odor2004universality,
  title={Universality classes in nonequilibrium lattice systems},
  author={{\'O}dor, G{\'e}za},
  journal={Reviews of modern physics},
  volume={76},
  number={3},
  pages={663--724},
  year={2004},
  publisher={APS}
}

@article{janssen1981nonequilibrium,
  title={On the nonequilibrium phase transition in reaction-diffusion systems with an absorbing stationary state},
  author={Janssen, Hans-Karl},
  journal={Zeitschrift f{\"u}r Physik B Condensed Matter},
  volume={42},
  number={2},
  pages={151--154},
  year={1981},
  publisher={Springer}
}

@inproceedings{grassberger1981phase,
  title={On phase transitions in Schl{\"o}gl’s second model},
  author={Grassberger, Peter},
  booktitle={Nonlinear Phenomena in Chemical Dynamics: Proceedings of an International Conference, Bordeaux, France, September 7--11, 1981},
  pages={262--262},
  year={1981},
  organization={Springer}
}

@article{janssen2005field,
  title={The field theory approach to percolation processes},
  author={Janssen, Hans-Karl and T{\"a}uber, Uwe C},
  journal={Annals of Physics},
  volume={315},
  number={1},
  pages={147--192},
  year={2005},
  publisher={Elsevier}
}

@article{le2015exact,
  title={Exact mapping of the stochastic field theory for Manna sandpiles to interfaces in random media},
  author={Le Doussal, Pierre and Wiese, Kay J{\"o}rg},
  journal={Physical review letters},
  volume={114},
  number={11},
  pages={110601},
  year={2015},
  publisher={APS}
}

@article{chatterjee2017multi,
  title={Multi-chain models of Conserved Lattice Gas},
  author={Chatterjee, Arijit and Mohanty, PK},
  journal={arXiv preprint arXiv:1707.09946},
  year={2017}
}

@article{kwon2015critical,
  title={Critical behavior of a fixed-energy Manna sandpile model for regular initial conditions in one dimension},
  author={Kwon, Sungchul and Kim, Jin Min},
  journal={Physical Review E},
  volume={92},
  number={6},
  pages={062149},
  year={2015},
  publisher={APS}
}

@article{lee2014critical,
  title={Critical behavior of absorbing phase transitions for models in the Manna class with natural initial states},
  author={Lee, Sang Bub},
  journal={Physical Review E},
  volume={89},
  number={6},
  pages={062133},
  year={2014},
  publisher={APS}
}

@article{yoneda2023neural,
  title={Neural network approach to scaling analysis of critical phenomena},
  author={Yoneda, Ryosuke and Harada, Kenji},
  journal={Physical Review E},
  volume={107},
  number={4},
  pages={044128},
  year={2023},
  publisher={APS}
}

@article{dou2026transformer,
  title={Transformer-Based Characterization of Criticality in Directed Percolation},
  author={Dou, Bozheng and Li, Wei},
  journal={arXiv preprint arXiv:2611.08527},
  year={2026}
}

@article{basu2012fixed,
  title={Fixed-energy sandpiles belong generically to directed percolation},
  author={Basu, Mahashweta and Basu, Urna and Bondyopadhyay, Sourish and Mohanty, PK and Hinrichsen, Haye},
  journal={Physical review letters},
  volume={109},
  number={1},
  pages={015702},
  year={2012},
  publisher={APS}
}

@article{lin2013network,
  title={Network in network},
  author={Lin, Min and Chen, Qiang and Yan, Shuicheng},
  journal={arXiv preprint arXiv:1312.4400},
  year={2013}
}

@inproceedings{devlin2019bert,
  title={Bert: Pre-training of deep bidirectional transformers for language understanding},
  author={Devlin, Jacob and Chang, Ming-Wei and Lee, Kenton and Toutanova, Kristina},
  booktitle={Proceedings of the 2019 conference of the North American chapter of the association for computational linguistics: human language technologies, volume 1 (long and short papers)},
  pages={4171--4186},
  year={2019}
}

@article{chertenkov2023finite,
  title={Finite-size analysis in neural network classification of critical phenomena},
  author={Chertenkov, Vladislav and Burovski, Evgeni and Shchur, Lev},
  journal={Physical Review E},
  volume={108},
  number={3},
  pages={L032102},
  year={2023},
  publisher={APS}
}

@incollection{efron1992bootstrap,
  title={Bootstrap methods: another look at the jackknife},
  author={Efron, Bradley},
  booktitle={Breakthroughs in statistics: Methodology and distribution},
  pages={569--593},
  year={1992},
  publisher={Springer}
}

@article{fisher1972scaling,
  title={Scaling theory for finite-size effects in the critical region},
  author={Fisher, Michael E and Barber, Michael N},
  journal={Physical review letters},
  volume={28},
  number={23},
  pages={1516},
  year={1972},
  publisher={APS}
}

@article{beach2018machine,
  title={Machine learning vortices at the Kosterlitz-Thouless transition},
  author={Beach, Matthew JS and Golubeva, Anna and Melko, Roger G},
  journal={Physical Review B},
  volume={97},
  number={4},
  pages={045207},
  year={2018},
  publisher={APS}
}

@article{liu2018discriminative,
  title={Discriminative cooperative networks for detecting phase transitions},
  author={Liu, Ye-Hua and Van Nieuwenburg, Evert PL},
  journal={Physical review letters},
  volume={120},
  number={17},
  pages={176401},
  year={2018},
  publisher={APS}
}

@article{ponte2017kernel,
  title={Kernel methods for interpretable machine learning of order parameters},
  author={Ponte, Pedro and Melko, Roger G},
  journal={Physical Review B},
  volume={96},
  number={20},
  pages={205146},
  year={2017},
  publisher={APS}
}

\end{document}